\documentclass{article}

\usepackage{amssymb}
\usepackage{amsmath}
\usepackage{hyperref}
\hypersetup{hidelinks}
\newcommand{\Aphi}{\mbox{A--$\phi$}}
\usepackage{xcolor}
\usepackage{algorithm}
\usepackage{algpseudocode}
\usepackage{algorithmicx}
\usepackage{graphicx}
\usepackage{lineno}
\usepackage{verbatim}
\usepackage{natbib}
\usepackage{subfig}
\usepackage{multirow}
\graphicspath{{./figures/}}

\usepackage{geometry}
\title{Matrix-free iterative solution of finite-difference frequency-domain controlled-source electromagnetic modelling}

\author{%
  Pengliang Yang$^{1}$\thanks{Email: ypl.2100@gmail.com} \and
  An Ping$^{2}$ \and
  Zhichao Peng$^{2}$\\
  $^{1}$Laoshan Laboratory, Qingdao, 266237, China\\
  $^{2}$Department of Mathematics, Hong Kong University of Science and Technology, China
}
\date{}
\begin{document}

\maketitle

\begin{abstract}
  Controlled-source electromagnetic (CSEM) methods are governed by low-frequency electromagnetic diffusion. Numerical simulation of CSEM requires solving the 3D diffusive Maxwell equations, typically discretized using frequency-domain finite-difference (FDFD) or finite-element methods across multiple frequencies. Each frequency involves millions of unknowns, leading to memory consumption and computational expense beyond the capacity of a single computer node and making direct solvers (e.g., Gaussian elimination) impractical for commercial marine CSEM applications involving hundreds of sources. To address this challenge, we develop two matrix-free iterative methods for 3D CSEM modelling that incorporate Dirichlet and air-earth boundary conditions. We introduce two preconditioners to accelerate convergence. For the Dirichlet boundary condition, a symmetric Gauss-Seidel (SGS) approximation is applied directly to the curl--curl equation in a matrix-free manner. To enforce the air-earth boundary condition, planar Fourier transforms used for wavenumber-domain manipulations make the matrix elements inaccessible, posing a significant challenge.
We design a Schur complement preconditioner that links systems with and without air based on domain decomposition. To our knowledge, this is the first application of the air-earth boundary condition in FDFD modelling using a preconditioned iterative approach. Numerical tests confirm the efficiency and accuracy of our methods: for flat-Earth or marine CSEM models, the second method demonstrates faster convergence.
\end{abstract}

\section{Introduction}

Controlled-source electromagnetic (CSEM) sounding is a well-established geophysical exploration technique for investigating subsurface structures, with applications in hydrocarbon detection, mineral exploration, and environmental studies. In marine environments, CSEM surveys typically employ an extended electric dipole source deployed in the water column. Electromagnetic (EM) field responses measured at multiple receiver locations provide critical insights into the spatial distribution of subsurface electrical resistivity related to hydrocarbon storage \citep{constable2007introduction,constable2010}. Recently, land CSEM has become an important topic in geothermal reservoir exploration \citep{streich2010imaging,darnet2020monitoring,castillo2021land,peng20233d}. The combination of CSEM and magnetotelluric (MT) data improves resistivity imaging of high-temperature geothermal systems; see, for example, \citet{liao20223}.

The governing physics of CSEM is described by quasi-static Maxwell's equations in the low-frequency regime, where EM fields exhibit diffusive behavior in conductive media \citep{um2007physics}. Accurate numerical modelling of this EM diffusion is essential for survey design, data interpretation, and subsurface resistivity characterization. A variety of computational approaches have been developed for this purpose, including:
finite-difference methods \citep{wang1993finite,newman1995frequency,smith1996conservative1,davydycheva2003efficient,streich20093d,Mittet_2010_HFD,Yang_2023_HFDNU},
finite element methods \citep{Zhu_2006_multigrid_FE_ch6,li20072d,schwarzbach2013gji,cai20143d,castillo2018petgem,rochlitz2019custem,nues2020GEMM3D}, and integral equation methods \citep{xiong1992electromagnetic,hursan2002contraction,zhdanov2006integral,Chen_2021_advanced}.
These techniques are implemented in both the time domain \citep{oristaglio1984diffusion,wang1993finite,Mittet_2010_HFD,Yang_2023_libEMM} and the frequency domain \citep{da2012finite,peng2021em3dani,borner2015three}, each offering distinct advantages depending on the application.

Among various numerical approaches, the frequency-domain finite-difference (FDFD) method has emerged as a powerful tool for solving Maxwell’s equations in CSEM applications. The FDFD approach discretizes the governing differential equations on a staggered Cartesian grid that supports compatible discrete curl and divergence operators. This method can be implemented straightforwardly to simulate the diffusive behavior of low-frequency EM fields in a highly heterogeneous Earth.

To implement FDFD for CSEM simulation, we must solve a linear system formed by the coefficients of the finite-difference discretization. However, solving the resulting large linear systems, each involving millions of unknowns per frequency, poses significant computational challenges. The memory requirements and computational costs become prohibitively high when using direct solvers (e.g., Gaussian elimination \citep{streich20093d}), especially for industrial-scale marine CSEM applications requiring solutions for hundreds of independent sources, whose system matrices may differ because of source-dependent meshing.
As an efficient alternative, iterative solvers have gained prominence due to their reduced memory footprint by seeking solutions in Krylov subspaces. Significant advances in this direction include developments such as \citep{newman1995frequency,smith1996conservative2,mulder2006multigrid,grayver2015parallel,weiss2023iterative,Yang_2024_multigrid}, demonstrating the potential of iterative approaches for large-scale CSEM simulations.

Recent studies address complementary aspects of computational efficiency in electromagnetic modelling. \citet{qin2025hp} develop an $hp$-adaptive finite-element approach, and \citet{weiss2025evaluation} evaluate a two-level iterative framework for forward and inverse modelling, including the Marlim R3D benchmark and multiple right-hand sides. \citet{wang2025adaptive} combine coordinate transformations with adaptive high-order finite elements for marine CSEM. For natural-source electromagnetic modelling, \citet{wang2025multicolor} develop a parallel FDFD multigrid solver using multicolor block-wise Gauss--Seidel smoothers. These studies motivate improvements in discretization, iterative solver design, and parallel efficiency. Our contribution focuses on matrix-free application of both the finite-difference operator and its preconditioner, including a spectral air-earth boundary operator and a Schur-complement-inspired preconditioner.

In this work, we present iterative algorithms for 3D CSEM modelling that eliminate the need for system matrix storage, significantly reducing memory overhead while maintaining computational efficiency. Our approach leverages transpose-free iterative solutions of Maxwell's equations, requiring only matrix-vector products rather than explicit matrix storage. We develop two implementations:
A conventional approach incorporates air as part of the resistivity model and uses Dirichlet boundary conditions on all sides of the model,
as well as an approach excluding air from the computational domain by implementing a top air-earth boundary condition.
The inherent ill-conditioning of the low-frequency diffusive Maxwell equations in conductive media necessitates careful preconditioner design so that the iterative algorithm can converge within a limited number of iterations.

This is certainly not the first matrix-free algorithm for frequency-domain CSEM modelling. Indeed, \citet{werthmuller2019emg3d} develop the Python code emg3d following the multigrid proposal of \citet{mulder2006multigrid}, based on a matrix-free implementation of the finite-integration technique. The line Gauss-Seidel smoother acts as a preconditioner to reduce high-frequency errors effectively at each iteration.
In our method, direct application of the symmetric Gauss-Seidel (SGS) approximation provides a simple matrix-free preconditioner for the first approach. For the second approach, we develop a novel domain decomposition strategy that approximately inverts the Schur complement, maintaining the matrix-free paradigm to improve convergence.

\section{Finite-difference modelling of EM diffusion}

The CSEM physics is governed by the diffusive Maxwell equations, which read in the frequency domain:
\begin{subequations}\label{eq:split}
 \begin{align}
 \nabla \times \mathbf{e} -\mathrm{i}\omega\mu   \mathbf{h} = \mathbf{0}, \label{eq:faraday}\\
 \nabla \times  \mathbf{h} -\boldsymbol{\sigma} \mathbf{e} =  \mathbf{j}_s, \label{eq:ampere}
 \end{align}
\end{subequations}
where $\mathbf{e}=(E_x,E_y,E_z)^{\mathrm{T}}$ and $\mathbf{h}=(H_x, H_y, H_z)^{\mathrm{T}}$ are the electric and magnetic fields, respectively; $\mathbf{j}_s=(J_{sx}, J_{sy}, J_{sz})^{\mathrm{T}}$ is the electric source current density. Here, the conductivity $\boldsymbol{\sigma}$ is a $3\times 3$ tensor (its inverse is the resistivity tensor $\boldsymbol{\rho}=\boldsymbol{\sigma}^{-1}$), while the magnetic permeability $\mu$ is usually considered constant with the vacuum value $\mu_0\simeq 4\pi\times 10^{-7}\,\mathrm{N}\,\mathrm{A}^{-2}$. Inserting the magnetic field $\mathbf{h}$ from equation \ref{eq:faraday} into equation \ref{eq:ampere} leads to the widely used curl--curl equation:
\begin{equation}\label{eq:doublecurl}
\nabla\times \nabla\times \mathbf{e} -\mathrm{i}\omega\mu\boldsymbol{\sigma} \mathbf{e} = \mathrm{i}\omega\mu  \mathbf{j}_s.
\end{equation}

\begin{figure}[!htb]
  \centering
  \includegraphics[width=0.7\linewidth]{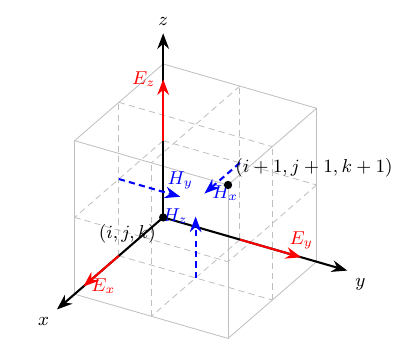}
  \caption{EM fields on the staggered grid: $E_x$, $E_y$, and $E_z$ lie on the cell edges, while $H_x$, $H_y$, $H_z$ reside at the center of cell faces.}\label{fig:staggeredgrid}
\end{figure}

\begin{figure}[!htb]
  \centering
  \includegraphics[width=0.7\linewidth]{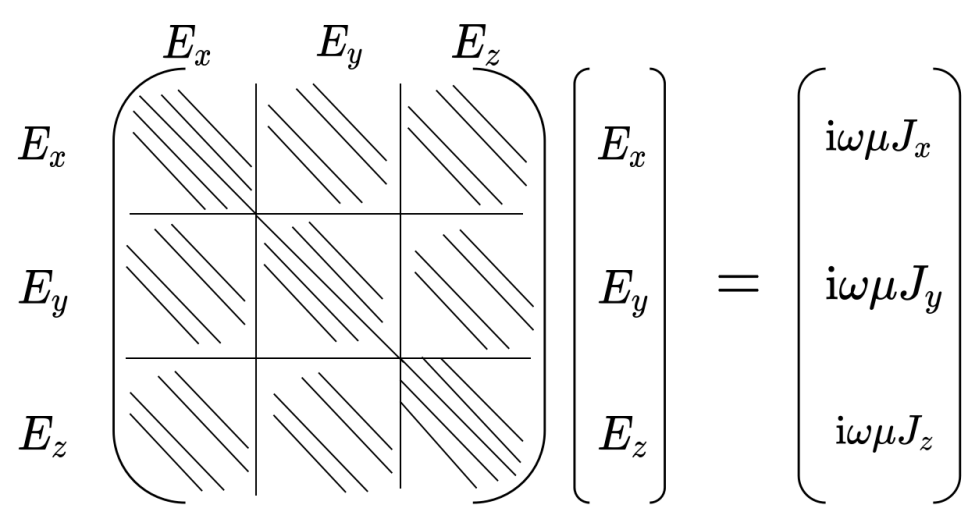}
  \caption{A graphic illustration of the sparsity pattern of the sparse banded matrix resulting from FDFD discretization}\label{fig:matrix}
\end{figure}

A finite-difference discretization of equation \ref{eq:doublecurl} on a staggered Yee grid is straightforward.
Let us denote the electrical fields over the staggered grid shown in Figure~\ref{fig:staggeredgrid} as
\begin{equation}
  \begin{cases}
  E_x(x_{i+0.5}, y_j, z_k)\equiv E_x|_{I,j,k},\\
  E_y(x_i, y_{j+0.5}, z_k)\equiv E_y|_{i,J,k},\\
  E_z(x_i, y_j, z_{k+0.5})\equiv E_z|_{i,j,K},\\
  \end{cases}
\end{equation}
where $i$, $j$, and $k$ are the node indices of the $x$, $y$, and $z$ coordinates; the staggered half-grid indices are denoted by capital letters $I:=i+0.5$, $J := j+0.5$, and $K:=k+0.5$. The node spacings centered at the integer nodes and halfway between them are denoted by $\Delta x_i,\Delta y_j, \Delta z_k$ and $\Delta x_I, \Delta y_J, \Delta z_K$, respectively. Assuming triaxial anisotropy (only the diagonal elements of the tensor $\boldsymbol{\sigma}$ are nonzero), the finite-difference discretization of equation \ref{eq:doublecurl} reads
\begingroup
\setlength{\arraycolsep}{2pt}
\begin{equation}
\begin{array}{ll}
  &\frac{1}{\Delta y_j} \left[
    \left( \frac{E_y|_{i+1,J,k}-E_y|_{i,J,k}}{\Delta x_{I}}
    - \frac{E_x|_{I,j+1,k}-E_x|_{I,j,k}}{\Delta y_{J}} \right)
    - \left( \frac{E_y|_{i+1,J-1,k}-E_y|_{i,J-1,k}}{\Delta x_{I}}
    - \frac{E_x|_{I,j,k}-E_x|_{I,j-1,k}}{\Delta y_{J-1}} \right)
  \right] \\
  &\quad -\frac{1}{\Delta z_k} \left[
    \left( \frac{E_x|_{I,j,k+1}-E_x|_{I,j,k}}{\Delta z_{K}}
    - \frac{E_z|_{i+1,j,K}-E_z|_{i,j,K}}{\Delta x_{I}} \right)
    - \left( \frac{E_x|_{I,j,k}-E_x|_{I,j,k-1}}{\Delta z_{K-1}}
    - \frac{E_z|_{i+1,j,K-1}-E_z|_{i,j,K-1}}{\Delta x_{I}} \right)
  \right] \\
  &\quad - \mathrm{i}\omega\mu\sigma_{xx} E_x|_{I,j,k} =\mathrm{i}\omega\mu J_{sx}|_{I,j,k},\label{eq:maxwell1}
\end{array}
\end{equation}
\begin{equation}
  \begin{array}{ll}
  &\frac{1}{\Delta z_k} \left[
    \left( \frac{E_z|_{i,j+1,K}-E_z|_{i,j,K}}{\Delta y_{J}}
    - \frac{E_y|_{i,J,k+1}-E_y|_{i,J,k}}{\Delta z_{K}} \right)
    - \left( \frac{E_z|_{i,j+1,K-1}-E_z|_{i,j,K-1}}{\Delta y_{J}}
    - \frac{E_y|_{i,J,k}-E_y|_{i,J,k-1}}{\Delta z_{K-1}} \right)
  \right] \\
  &\quad -\frac{1}{\Delta x_i} \left[
    \left( \frac{E_y|_{i+1,J,k}-E_y|_{i,J,k}}{\Delta x_{I}}
    - \frac{E_x|_{I,j+1,k}-E_x|_{I,j,k}}{\Delta y_{J}} \right)
    - \left( \frac{E_y|_{i,J,k}-E_y|_{i-1,J,k}}{\Delta x_{I-1}}
    - \frac{E_x|_{I-1,j+1,k}-E_x|_{I-1,j,k}}{\Delta y_{J}} \right)
  \right] \\
  &\quad -\mathrm{i}\omega\mu\sigma_{yy} E_y|_{i,J,k} =\mathrm{i}\omega\mu J_{sy}|_{i,J,k},\label{eq:maxwell2}\\
  \end{array}
\end{equation}
\begin{equation}
  \begin{array}{ll}
  &\frac{1}{\Delta x_i} \left[
    \left( \frac{E_x|_{I,j,k+1}-E_x|_{I,j,k}}{\Delta z_{K}}
    - \frac{E_z|_{i+1,j,K}-E_z|_{i,j,K}}{\Delta x_{I}} \right)
    - \left( \frac{E_x|_{I-1,j,k+1}-E_x|_{I-1,j,k}}{\Delta z_{K}}
    - \frac{E_z|_{i,j,K}-E_z|_{i-1,j,K}}{\Delta x_{I-1}} \right)
  \right] \\
  &\quad - \frac{1}{\Delta y_j} \left[
    \left( \frac{E_z|_{i,j+1,K}-E_z|_{i,j,K}}{\Delta y_{J}}
    - \frac{E_y|_{i,J,k+1}-E_y|_{i,J,k}}{\Delta z_{K}} \right)
    - \left( \frac{E_z|_{i,j,K}-E_z|_{i,j-1,K}}{\Delta y_{J-1}}
    - \frac{E_y|_{i,J-1,k+1}-E_y|_{i,J-1,k}}{\Delta z_{K}} \right)
  \right] \\
    &\quad -\mathrm{i}\omega\mu\sigma_{zz} E_z|_{i,j,K} =\mathrm{i}\omega\mu J_{sz}|_{i,j,K},\label{eq:maxwell3}
\end{array}
\end{equation}
\endgroup
which forms the discretized linear system $\mathbf{A}_{\mathrm{E}} \mathbf{e} = \mathbf{b}$, where the system matrix and right-hand side are $\mathbf{A}_{\mathrm{E}}=\nabla\times \nabla\times -\mathrm{i}\omega\mu\boldsymbol{\sigma} $ and $\mathbf{b}:=\mathrm{i}\omega\mu\mathbf{j}_s$, respectively. All diagonal elements of the matrix $\mathbf{A}_{\mathrm{E}}$ are complex-valued, while all off-diagonal elements are real-valued.
According to \citet{newman1995frequency}, multiplying equations \ref{eq:maxwell1}, \ref{eq:maxwell2}, and \ref{eq:maxwell3} by the dual volumes $\Delta x_I\Delta y_j \Delta z_k$, $\Delta x_i\Delta y_J\Delta z_k$, and $\Delta x_i\Delta y_j \Delta z_K$, respectively, yields a linear system with a symmetric (but not Hermitian) matrix $\mathbf{A}_{\mathrm{E}}$, equivalent to the finite-volume discretization.
 A careful analysis of equations \ref{eq:maxwell1}, \ref{eq:maxwell2}, and \ref{eq:maxwell3} reveals that the system matrix $\mathbf{A}_{\mathrm{E}}$ is a sparse banded matrix, as illustrated in Figure~\ref{fig:matrix}. Each row of the matrix, except those corresponding to boundaries, has 13 nonzero coefficients, including 5 coefficients in the diagonal blocks and 8 coefficients in off-diagonal blocks. The nonzero elements of the matrix can be stored using compressed sparse-data formats, i.e., compressed sparse row/column (CSR/CSC) or coordinate (COO) format. Despite data compression, this approach still consumes a large amount of memory for large-scale modelling. Most, if not all, FDFD-based EM-modelling algorithms store the elements of the system matrix explicitly, including air as part of the medium properties.

\section{Matrix-free algorithms}

When applying iterative algorithms, all that we need is the product of the system matrix and a vector. We now detail two methods for constructing matrix-vector products in a matrix-free manner at each iteration. The first method employs a Dirichlet boundary condition, assuming that the EM fields vanish at an infinite distance. This requires several thick air layers of increasing size at the top of the modelling grid. The second method pays special attention to the air-earth interface: a special boundary condition is enforced to avoid the extremely high medium contrast by excluding air from the medium properties.

\subsection{Method 1: Matrix-free algorithm via Dirichlet boundary condition}

Eliminating the magnetic field from the coupled Maxwell equations yields the electric-field curl--curl system in equation \ref{eq:doublecurl}. This reduces the number of primary field unknowns relative to solving for both electric and magnetic fields. In our matrix-free implementation, only the electric field is an iterative unknown, and the magnetic field is a temporary array used to evaluate the two curls. Although only the electric field $\mathbf{e}=(E_x, E_y, E_z)^{\mathrm{T}}$ serves as the unknown vector, we perform FDFD discretization directly using Faraday's law and Amp\`{e}re's law in equations \ref{eq:faraday} and \ref{eq:ampere}, using magnetic fields centered on each cell face of the staggered grid (cf. Figure~\ref{fig:staggeredgrid}):
\begin{equation}
  \begin{cases}
  H_x(x_i, y_{j+0.5}, z_{k+0.5}) \equiv H_x|_{i,J,K},\\
  H_y(x_{i+0.5}, y_j, z_{k+0.5}) \equiv H_y|_{I,j,K},\\
  H_z(x_{i+0.5}, y_{j+0.5}, z_k) \equiv H_z|_{I,J,k}.
  \end{cases}
\end{equation}
A second-order finite-difference discretization of equations \ref{eq:faraday} and \ref{eq:ampere}, expressed component-wise, is
\begin{subequations}\label{eq:step1}
  \begin{align}
    H_x|_{i,J,K} \simeq \frac{1}{\mathrm{i}\omega\mu}(\frac{E_z|_{i,j+1,K}-E_z|_{i,j,K}}{\Delta y_J} -\frac{E_y|_{i,J,k+1}-E_y|_{i,J,k}}{\Delta z_K}), \\
    H_y|_{I,j,K} \simeq \frac{1}{\mathrm{i}\omega\mu}(\frac{E_x|_{I,j,k+1}-E_x|_{I,j,k}}{\Delta z_K} - \frac{E_z|_{i+1,j,K}-E_z|_{i,j,K}}{\Delta x_I}), \\
    H_z|_{I,J,k} \simeq \frac{1}{\mathrm{i}\omega\mu}(\frac{E_y|_{i+1,J,k}-E_y|_{i,J,k}}{\Delta x_I} - \frac{E_x|_{I,j+1,k}-E_x|_{I,j,k}}{\Delta y_J}),
\end{align}
\end{subequations}
and
\begin{subequations}\label{eq:step2}
  \begin{align}
    (\frac{H_z|_{I,J,k}-H_z|_{I,J-1,k}}{\Delta y_j} - \frac{H_y|_{I,j,K}-H_y|_{I,j,K-1}}{\Delta z_k})-\sigma_{xx} E_x|_{I,j,k} = J_{sx}|_{I,j,k},\\
    (\frac{H_x|_{i,J,K}-H_x|_{i,J,K-1}}{\Delta z_k} - \frac{H_z|_{I,J,k}-H_z|_{I-1,J,k}}{\Delta x_i})-\sigma_{yy} E_y|_{i,J,k} = J_{sy}|_{i,J,k},\\
    (\frac{H_y|_{I,j,K}-H_y|_{I-1,j,K}}{\Delta x_i} - \frac{H_x|_{i,J,K}-H_x|_{i,J-1,K}}{\Delta y_j})-\sigma_{zz} E_z|_{i,j,K} = J_{sz}|_{i,j,K}.
  \end{align}
\end{subequations}
Note that our implementation is a finite-difference method without cell-volume multiplication, corresponding to scaling both sides of equation \ref{eq:doublecurl} by the factor $(\mathrm{i}\omega\mu)^{-1}$, i.e., $(\mathrm{i}\omega\mu)^{-1}\nabla\times\nabla\times \mathbf{e} - \boldsymbol{\sigma}  \mathbf{e} = \mathbf{j}_s$. The vectorized magnetic field $\mathbf{h}$ is used as an intermediate variable to facilitate computation. This two-step approach is mathematically equivalent to direct discretization of the curl--curl equation through equations \ref{eq:maxwell1}, \ref{eq:maxwell2}, and \ref{eq:maxwell3}.
This approach enforces correct staggering and automatically handles field indexing and averaging issues. More importantly, it avoids computing the magnetic field twice at each grid point when evaluating the second curl operator, making the computation more efficient by reusing values stored in memory.
  Adopting this two-step strategy is mandatory for Method 2 because the working variable during iterations is the electric field $\mathbf{e}$, while the air-earth boundary condition is applied through the magnetic field $\mathbf{h}$, imposing implicit constraints on $\mathbf{e}$ at the top layer.

\subsection{Method 2: Matrix-free algorithm via top air-earth boundary condition}

In this paper, we develop a matrix-free FDFD modelling method using the air-earth boundary condition established by \citet{wang1993finite}. The motivation is to avoid the high medium contrast around the air-earth interface for land CSEM or the air-water interface for marine CSEM ($\rho_{\mathrm{air}}\approx 10^{12} \Omega\,\mathrm{m}$, $\rho_{\mathrm{water}}\approx 0.3  \Omega\,\mathrm{m}$, and $\rho_{\mathrm{earth}}\approx 1\text{--}2 \Omega\,\mathrm{m}$).
In the air, the scalar air conductivity $\sigma=1/\rho$ is close to zero. Without any electrical source, equation \ref{eq:ampere} then reduces to $\nabla\times \mathbf{h} = (\partial_y H_z-\partial_z H_y, \partial_z H_x-\partial_x H_z, \partial_x H_y-\partial_y H_x)^{\mathrm{T}}= \mathbf{0}$, which leads to the wave-number domain relation
\begin{equation}
  \begin{cases}
    \tilde{H}_x (k_x,k_y,z=0)= \frac{k_x}{k_z} \tilde{H}_z(k_x,k_y,z=0), \\
    \tilde{H}_y(k_x,k_y,z=0)=\frac{k_y}{k_z} \tilde{H}_z(k_x,k_y,z=0),
    \end{cases}
\end{equation}
Here, $z$ increases downward, so that the air occupies $z<0$. The quantities $k_x$, $k_y$, and $k_z$ are wavenumbers in the $x$, $y$, and $z$ directions, respectively. Note that we follow the physicists' convention for the Fourier transform throughout this paper, i.e., $\partial_t \leftrightarrow -\mathrm{i}\omega$ and $\partial_x \leftrightarrow \mathrm{i}k_x$.
 Applying the divergence-free condition $\nabla\cdot  \mathbf{h}=0$ to $\nabla\times\nabla\times \mathbf{h}=\nabla(\nabla\cdot \mathbf{h})-\Delta  \mathbf{h}$ gives the Laplace equation $\Delta \mathbf{h} = 0$ in the air, implying $k_x^2 + k_y^2 + k_z^2=0$ and hence $k_z=\pm \mathrm{i} \sqrt{k_x^2 + k_y^2}$. To ensure that the field vanishes at an infinite distance ($ \mathbf{h}\rightarrow 0$ as $|z|\rightarrow \infty$), we choose $k_z=-\mathrm{i} \sqrt{k_x^2 + k_y^2}$ to obtain exponential decay of the EM fields in the vertical direction. After calculating the magnetic field using equation \ref{eq:step1}, we compute a ghost layer of the horizontal components $H_x$ and $H_y$ at $z=-0.5\Delta z$  ($\Delta z$ is the size of the topmost FD cell) based on the vertical component $H_z$ at the air-water or air-earth interface (at $z=0$), before proceeding with equation \ref{eq:step2}:
 \begin{equation}\label{eq:air}
   \begin{cases}
     \tilde{H}_x(k_x,k_y,z=-0.5\Delta z)=\frac{\mathrm{i} k_x}{\sqrt{k_x^2+k_y^2}} e^{-0.5\Delta z\sqrt{k_x^2+k_y^2}}\tilde{H}_z(k_x,k_y,z=0), \\
     \tilde{H}_y(k_x,k_y,z=-0.5\Delta z)=\frac{\mathrm{i}k_y}{\sqrt{k_x^2+k_y^2}} e^{-0.5\Delta z\sqrt{k_x^2+k_y^2}}\tilde{H}_z(k_x,k_y,z=0).
     \end{cases}
 \end{equation}
  At $k_x=k_y=0$, the multipliers in equation \ref{eq:air} are set to zero, consistent with excluding a spatially constant magnetic field that does not decay in the air. To predict air waves accurately, it is crucial to adapt equation \ref{eq:air} to account for grid staggering (i.e., by multiplying by the complex factors $e^{-\mathrm{i}k_x\Delta x/2}$ and $e^{-\mathrm{i}k_y\Delta y/2}$).
  These wavenumber-domain manipulations are conducted on a uniform grid using a 2D fast Fourier transform. Consequently, transitions between the uniform and nonuniform grids must be performed using bilinear interpolation. The interpolation weights can be precomputed for efficient implementation.

The above provides a numerical procedure for forming a matrix-vector product involving the air-earth boundary condition in a matrix-free fashion. This proposal has not been considered in the FDFD-based EM-modelling literature because of the following two significant challenges:
\begin{itemize}
\item The implementation of the air-earth boundary condition involves a 2D planar Fourier transform for wavenumber-domain spectral division. A linear operation diagonalizable in the Fourier domain on the uniform periodic FFT grid corresponds to a block-circulant Toeplitz structure \citep{Vogel_2002_TVR} associated with a large dense matrix whose elements are not explicitly known. Consequently, this boundary operator cannot be represented by the original local sparse stencil without additional treatment; FFT application avoids explicitly storing the dense coupling.

\item Solving the above ill-conditioned linear system using iterative methods requires a good preconditioner to achieve the required accuracy within a limited number of iterations. Unfortunately, preconditioners that demand explicit knowledge of the elements of the original matrix, i.e., Jacobi preconditioning, ILU (incomplete LU decomposition) preconditioning \citep{Saad_2003_IMS}, potential-field preconditioning with Helmholtz decomposition \citep{haber2000fast,Haber2015book}, and algebraic multigrid \citep{koldan2014algebraic}, are difficult to use.

\end{itemize}

\section{Preconditioning}

When the frequency is very low ($\omega\approx 0$) and/or the conductivity is very small (i.e., when air is present, $\boldsymbol{\sigma} \approx \mathbf{0}$), the second term in addition to the curl--curl operator becomes negligible. Since $\nabla\times \mathbf{e}=\nabla\times (\mathbf{e}+\nabla \phi)$ holds for an arbitrary scalar potential $\phi$, the large nullspace of the curl--curl operator implies that the limiting operator has a large nullspace unless additional constraints remove these modes. For small but nonzero frequency and conductivity, these modes form a near-nullspace that can make the system highly ill-conditioned and slow iterative convergence. Consequently, preconditioning is mandatory to ensure the convergence of iterative solvers for diffusive EM modelling.

\subsection{Direct LU-SGS preconditioner for Method 1}

We adopt the simple symmetric Gauss-Seidel (SGS) scheme for matrix-free preconditioning. As its name implies, SGS includes two Gauss-Seidel sweeps, a forward sweep and a backward sweep, in one iteration to solve the linear system $\mathbf{A} \bar{\mathbf{x}}=\mathbf{b}$:
\begin{subequations}
  \begin{align}
    \bar{\mathbf{x}}^{k+1/2} =& (\mathbf{D}+\mathbf{L})^{-1}(\mathbf{b}-\mathbf{U}\bar{\mathbf{x}}^k), \label{eq:forwardsweep}\\
    \bar{\mathbf{x}}^{k+1} =& (\mathbf{D}+\mathbf{U})^{-1}(\mathbf{b}-\mathbf{L}\bar{\mathbf{x}}^{k+1/2}), \label{eq:backwardsweep}
    \end{align}
\end{subequations}
where $\mathbf{D}$, $\mathbf{U}$, and $\mathbf{L}$ are the diagonal, strictly upper triangular, and strictly lower triangular parts of the matrix $\mathbf{A}$, i.e., $\mathbf{A}=\mathbf{D}+\mathbf{L}+\mathbf{U}$. Both forward and backward sweeps can be performed in a matrix-free fashion: each element of the unknown vector can be updated on the fly while other elements, whether updated or not, are retained in the same memory unit. Inserting equation \ref{eq:forwardsweep} into equation \ref{eq:backwardsweep} gives
\begin{equation}
  \bar{\mathbf{x}}^{k+1} = (\mathbf{D}+\mathbf{U})^{-1}\mathbf{L}(\mathbf{D}+\mathbf{L})^{-1}\mathbf{U} \bar{\mathbf{x}}^k
  + \underbrace{(\mathbf{D}+\mathbf{U})^{-1}\mathbf{D}(\mathbf{D}+\mathbf{L})^{-1}}_{\mathbf{M}_{\mathrm{SGS}}^{-1}}\mathbf{b}.
\end{equation}
By setting the input vector $\bar{\mathbf{x}}^k=\mathbf{0}$, preconditioning the iterative algorithm using SGS amounts to approximating the system matrix $\mathbf{A}$ with
\begin{equation}\label{eq:lusgs}
\mathbf{M}_{\mathrm{SGS}} = (\mathbf{D}+\mathbf{L})\mathbf{D}^{-1}(\mathbf{D}+\mathbf{U}) \approx \mathbf{A},
\end{equation}
by dropping the term $\mathbf{A}-\mathbf{M}_{\mathrm{SGS}}=-\mathbf{LD}^{-1}\mathbf{U}$. Since $(\mathbf{D}+\mathbf{L}) \mathbf{D}^{-1}=\mathbf{I} + \mathbf{LD}^{-1}$ is a lower triangular matrix with unit diagonals while $\mathbf{D+U}$ is an upper triangular matrix, SGS is indeed a special case of lower-upper (LU) triangular matrix decomposition. It is sometimes referred to as LU-SGS and D-ILU in \citet[p.40]{Barret_1994_TSL}, see more details in \citet[equations 10.16 and 10.20, chapter 10.2 and 10.3]{Saad_2003_IMS}.
The two-step approach, which first computes the magnetic field via equation \ref{eq:step1} and then computes the final matrix-vector product via equation \ref{eq:step2}, does not permit an immediate Gauss-Seidel update. As a result, we use equations \ref{eq:maxwell1}, \ref{eq:maxwell2}, and \ref{eq:maxwell3} for matrix-free Gauss-Seidel updates, which can be performed efficiently in place through forward and backward sweeps.

\subsection{Schur complement preconditioner for Method 2}

We also construct a matrix-free preconditioner for Method 2 based on a natural domain decomposition by establishing the connection between an extended system and the Schur complement. The electric-field vector is split into two parts, $\mathbf{e}=(\mathbf{e}^{\mathrm{earth}},\mathbf{e}^{\mathrm{air}})^{\mathrm{T}}$, with $\mathbf{e}^{\mathrm{earth}}$ representing the field in the conducting domain, including seawater and formations, and $\mathbf{e}^{\mathrm{air}}$ representing the field in the air. Meanwhile, the finite-difference-discretized coefficient matrix $\mathbf{A}_{\mathrm{E}}$ is split into $2\times 2$ blocks. The unscaled linear system in equation \ref{eq:doublecurl}, with $\mathbf{b}_{\mathrm{earth}}=\mathrm{i}\omega\mu\mathbf{j}_s$ restricted to the conducting domain, then becomes
\begin{equation}\label{eq:blocksplitting}
  \underbrace{\begin{bmatrix}
      \mathbf{A}_{11} & \mathbf{A}_{12}\\
      \mathbf{A}_{21} & \mathbf{A}_{22}
  \end{bmatrix}}_{\mathbf{A}_{\mathrm{E}}}\begin{bmatrix}
    \mathbf{e}^{\mathrm{earth}}\\
    \mathbf{e}^{\mathrm{air}}
  \end{bmatrix}=\begin{bmatrix}
  \mathbf{b}_{\mathrm{earth}}\\
  \mathbf{0}
  \end{bmatrix},
\end{equation}
which is equivalent to
\begin{subequations}
  \begin{align}
    \mathbf{A}_{11} \mathbf{e}^{\mathrm{earth}} + \mathbf{A}_{12} \mathbf{e}^{\mathrm{air}} =& \mathbf{b}_{\mathrm{earth}},\label{eq:sub1}\\
    \mathbf{A}_{21} \mathbf{e}^{\mathrm{earth}} + \mathbf{A}_{22} \mathbf{e}^{\mathrm{air}} =& \mathbf{0}.\label{eq:sub2}
  \end{align}
\end{subequations}
In equation~\ref{eq:blocksplitting}, we have tacitly used the fact that there is no source in the air (the marine or land CSEM source is located in seawater or Earth). According to equation \ref{eq:sub2}, $\mathbf{e}^{\mathrm{air}}$ can be expressed in terms of $\mathbf{e}^{\mathrm{earth}}$:
\begin{equation}
\mathbf{e}^{\mathrm{air}} = -\mathbf{A}_{22}^{-1} \mathbf{A}_{21} \mathbf{e}^{\mathrm{earth}}.
\end{equation}
Inserting the expression of $\mathbf{e}^{\mathrm{air}}$ into equation \ref{eq:sub1} leads to a linear system for $\mathbf{e}^{\mathrm{earth}}$ solely:
\begin{equation}\label{eq:eearth}
\underbrace{(\mathbf{A}_{11}-\mathbf{A}_{12}\mathbf{A}_{22}^{-1}\mathbf{A}_{21})}_{\mathbf{S}} \mathbf{e}^{\mathrm{earth}} = \mathbf{b}_{\mathrm{earth}},
\end{equation}
where the reduced system matrix $\mathbf{S}$ is commonly referred to as the Schur complement associated with $\mathbf{e}^{\mathrm{earth}}$ \citep[Chapter 14.2.1]{Saad_2003_IMS}. Assuming that $\mathbf{A}_{22}$ and the full extended system are nonsingular, its inverse follows from
\begin{equation}\label{eq:preco}
  \mathbf{S}^{-1} = \begin{bmatrix}
    \mathbf{I} & \mathbf{0}
  \end{bmatrix}\begin{bmatrix}
    \mathbf{A}_{11} & \mathbf{A}_{12}\\
    \mathbf{A}_{21} & \mathbf{A}_{22}
  \end{bmatrix}^{-1}\begin{bmatrix}
    \mathbf{I}\\
    \mathbf{0}
    \end{bmatrix}
\end{equation}
thanks to the block matrix inverse formula
\begin{equation}
  \begin{bmatrix}
    \mathbf{A}_{11} & \mathbf{A}_{12}\\
    \mathbf{A}_{21} & \mathbf{A}_{22}
  \end{bmatrix}^{-1}=\begin{bmatrix}
  (\mathbf{A}_{11} - \mathbf{A}_{12}\mathbf{A}_{22}^{-1}\mathbf{A}_{21})^{-1} & -(\mathbf{A}_{11} - \mathbf{A}_{12}\mathbf{A}_{22}^{-1}\mathbf{A}_{21})^{-1}\mathbf{A}_{12}\mathbf{A}_{22}^{-1}\\
  -\mathbf{A}_{22}^{-1}\mathbf{A}_{21}(\mathbf{A}_{11} - \mathbf{A}_{12}\mathbf{A}_{22}^{-1}\mathbf{A}_{21})^{-1} & \mathbf{A}_{22}^{-1} + \mathbf{A}_{22}^{-1}\mathbf{A}_{21}(\mathbf{A}_{11} - \mathbf{A}_{12}\mathbf{A}_{22}^{-1}\mathbf{A}_{21})^{-1}\mathbf{A}_{12}\mathbf{A}_{22}^{-1}
  \end{bmatrix}.
\end{equation}
Note that Method 2, which uses the air-earth boundary condition, shares the same electric field as Method 1, which includes air. Equation \eqref{eq:eearth} clearly demonstrates that the simulation using the air-earth boundary condition corresponds to inversion of the matrix block $\mathbf{A}_{11}$ perturbed by $\mathbf{A}_{12}\mathbf{A}_{22}^{-1}\mathbf{A}_{21}$, which represents the impact of the boundary condition due to the interaction between air and Earth. Consequently, a new preconditioner for the air-earth boundary approach can be obtained from equation \eqref{eq:preco}:
\begin{equation}
\mathbf{M}_S^{-1} = \mathbf{R} \mathbf{M}_{\text{SGS}}^{-1} \mathbf{R}^\mathrm{T} \approx \mathbf{S}^{-1}
\end{equation}
where $\mathbf{M}_{\text{SGS}}^{-1}$ is the LU-SGS approximation of $\mathbf{A}_E^{-1}$, while $\mathbf{R}=[\mathbf{I}, \mathbf{0}]$ and $\mathbf{R}^\mathrm{T}=[\mathbf{I}, \mathbf{0}]^\mathrm{T}$ are restriction and prolongation operators, respectively. The approximate inverse of $\mathbf{S}$ can be computed in the following three steps:
\begin{enumerate}
\item Expand the solution space by padding the input vector (the right-hand side in matrix-free iterations) with zeros. This amounts to the action of prolongation $\mathbf{R}^{\mathrm{T}}$.

\item Approximately solve the linear system using LU-SGS with air included as part of the medium.
\item Truncate the solution to the grid points corresponding to the Earth. This corresponds to the application of restriction $\mathbf{R}$.
\end{enumerate}

Our preconditioner is much simpler than the conventional \Aphi{} preconditioner (Appendix~\ref{app:aphi}), whose vector and scalar potential variables are denoted here by $\mathbf{a}$ and $\phi$, respectively.
 It involves fewer floating-point operations in complex arithmetic. Since most EM solvers and preconditioners, including the \Aphi{} preconditioner, use sparse compressed-storage formats, the memory savings of a matrix-free implementation for matrix-vector products and preconditioning can be dramatic. This is detailed below.

\section{Algorithmic implementation}

Transpose-free Krylov subspace solvers can be applied to solve the CSEM modelling problem in an iterative manner. Among them, we choose preconditioned biconjugate gradient stabilized (BiCGSTAB) method \citep{vogel2007flexible,chen2016analysis} as our default solver. We focus on the right preconditioning to ensure that the residual is consistent with the unpreconditioned algorithm to monitor the convergence for terminating iterations.  The basic steps are listed in Algorithm~\ref{alg:bicgstab}, using $(\mathbf{u},\mathbf{v})=\sum_j u_j\overline{v_j}$, which is linear in its first argument. The pseudocode shows the recurrence for nonzero denominators; convergence checks and breakdown handling are required in practical implementations.
 Indeed, the fast convergence of preconditioned BiCGSTAB algorithm has been confirmed in EM modelling by \citet{smith1996conservative2} and the SimPEG package using Jacobi preconditioner \citep{cockett2015simpeg}.
GMRES is another robust solver for nonsymmetric linear systems, but its storage grows with the number of retained Krylov vectors. It has been used in PETGEM \citep{castillo2018petgem} and EMFEM \citep{qin2023emfem}.

\begin{algorithm}[H]
  \caption{Right preconditioned BiCGSTAB with preconditioner $\mathbf{M}$ \citep{chen2016analysis} for solving $\mathbf{A}\bar{\mathbf{x}}=\mathbf{b}$}\label{alg:bicgstab}
  \begin{algorithmic}[1]
    \State $\mathbf{r}_0=\mathbf{b}-\mathbf{A}\bar{\mathbf{x}}_0$, $\tilde{\mathbf{r}}_0$ arbitrary but $(\tilde{\mathbf{r}}_0,\mathbf{r}_0)\neq 0$
    \State $\mathbf{p}_0 = \mathbf{r}_0$
    \For{$k=0,1,\cdots $ until convergence}
    \State $\tilde{\mathbf{p}}_k=\mathbf{M}^{-1}\mathbf{p}_k$
    \State $\alpha_k = (\mathbf{r}_k , \tilde{\mathbf{r}}_0 )/(\mathbf{A}\tilde{\mathbf{p}}_k, \tilde{\mathbf{r}}_0 )$
    \State $\mathbf{s}_k=\mathbf{r}_k-\alpha_k \mathbf{A}\tilde{\mathbf{p}}_k$
    \State $\tilde{\mathbf{s}}_k=\mathbf{M}^{-1}\mathbf{s}_k$
    \State $\omega_k = (\mathbf{s}_k , \mathbf{A}\tilde{\mathbf{s}}_k )/(\mathbf{A}\tilde{\mathbf{s}}_k,\mathbf{A}\tilde{\mathbf{s}}_k ) $
    \State $\bar{\mathbf{x}}_{k+1} = \bar{\mathbf{x}}_k + \alpha_k  \tilde{\mathbf{p}}_k + \omega_k \tilde{\mathbf{s}}_k$
    \State $\mathbf{r}_{k+1}=\mathbf{s}_k-\omega_k \mathbf{A}\tilde{\mathbf{s}}_k$
    \State $\beta_k = (\mathbf{r}_{k+1},\tilde{\mathbf{r}}_0 )/(\mathbf{r}_k,\tilde{\mathbf{r}}_0 )\cdot \alpha_k/\omega_k$
    \State $\mathbf{p}_{k+1}=\mathbf{r}_{k+1}+\beta_k(\mathbf{p}_k-\omega_k \mathbf{A}\tilde{\mathbf{p}}_k)$
    \EndFor
  \end{algorithmic}
\end{algorithm}

Reverse communication provides a succinct yet reliable mechanism to insert all FDFD segments into the framework of the linear solver for efficient implementation. This mechanism has been widely used in Fortran programming \citep{markus2012modern} to facilitate the code jumping out or into the same break point based on a given flag. We implement the modelling algorithm using C programming language following this principle. Similar to \citet{Yang_2024_multigrid}, we split each independent computational module into three parts: an initialization routine to make a copy for the pointer of EM fields while allocating memory for required variables;  a functionality application routine which may be called repeatedly to perform the same evaluation with different input; and a deallocation routine to free the memory for variables at the end of their life cycle. In terms of the functionalities, these three parts correspond to constructor, public member function, and destructor in a C++ class. We consistently apply this mechanism to code different modules, i.e., the acquisition geometry of sources and receivers, reading and releasing resistivity models and coordinates of electromagnetic field, model domain extension, FDFD discretization, air-earth boundary condition and LU-SGS preconditioner etc.

\section{Significance in memory reduction}\label{sec:memorysaving}

\begin{figure}[!htb]
  \centering
  \includegraphics[width=0.7\linewidth]{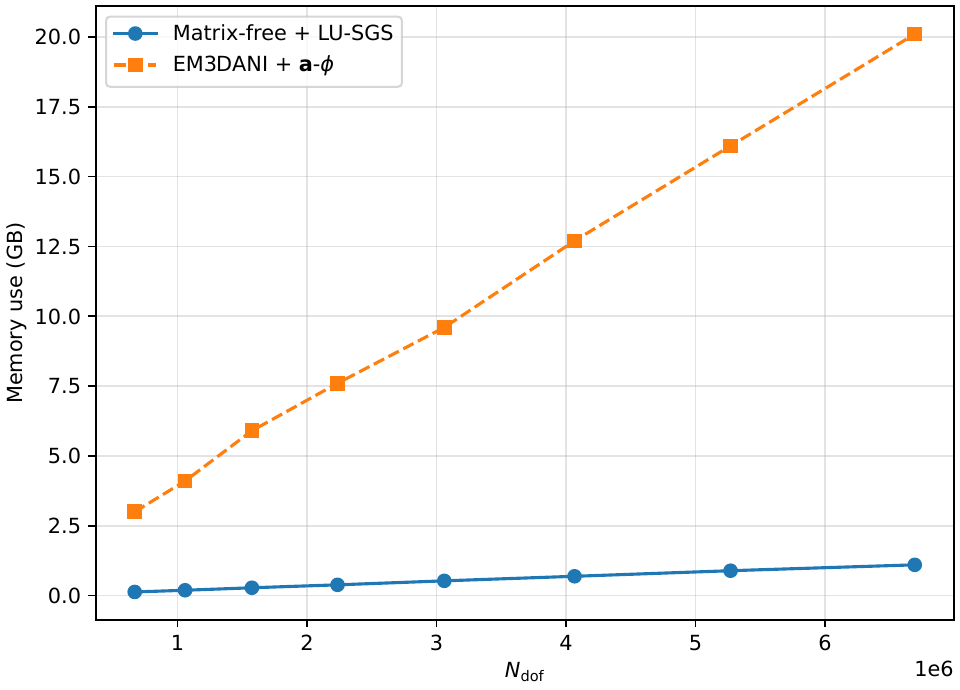}
  \caption{Memory use of complete solver implementations: EM3DANI with stored sparse matrices and \Aphi{} preconditioning, and our matrix-free solver with LU-SGS-based preconditioning. Both operator storage and preconditioning contribute to the difference. For cubic grids, $N_{\mathrm{dof}}=3n(n+1)^2$.}\label{fig:memory}
\end{figure}

We compare the memory use of two complete solver implementations: EM3DANI \citep{peng2021em3dani}, which stores sparse operators in Julia's CSC format and uses an \Aphi{} preconditioner, and our matrix-free implementation with LU-SGS-based preconditioning. The difference in Figure~\ref{fig:memory} includes both the elimination of stored system-matrix coefficients and the use of a simpler, more memory-efficient preconditioner. It is not an isolated measurement of the effect of matrix-free multiplication with all other solver components held fixed.
Consider a finite-difference grid of size $ N = n_1 \times n_2 \times n_3 $. The electric-field components $E_x$, $E_y$, and $E_z$ have  $n_1(n_2+1)(n_3+1)$, $(n_1+1)n_2(n_3+1)$, and $(n_1+1)(n_2+1)n_3$ unknowns, respectively. The degrees of freedom $N_{\mathrm{dof}}$ corresponding to the whole electric field vector $\mathbf{e}=(E_x,E_y,E_z)^{\mathrm{T}}$ are the sum of these three.
Figure~\ref{fig:memory} shows a linear law of the peak memory usage  for both approaches as the size of the model increases measured via $N_{\mathrm{dof}}$.
The EM3DANI implementation consumes memory rapidly, exceeding 20 GB for a grid of $130^3$ cells, corresponding to $N_{\mathrm{dof}}=6692790$. In contrast, our matrix-free method uses less than 1.5 GB for the same problem - a reduction of more than an order of magnitude. This dramatic efficiency gain has significant commercial implications for industrial-scale marine CSEM applications, which typically involve hundreds of sources.  With source-dependent meshing, savings in aggregate storage can increase with the number of simultaneously resident source problems. For sequential solves, peak memory does not scale with the total number of sources.

The dramatic memory saving of our method stems from two factors: (1) matrix-free implementation of system matrix and (2) a more memory-efficient preconditioning strategy compared to the \Aphi{} preconditioner that EM3DANI relies on.  The memory footprint of a sparse matrix is dominated by its non-zero entries ($\mathrm{nnz}$). To quantify the memory savings of our matrix-free approach, we estimate the memory overhead of the matrix-storage in EM3DANI and compare it with ours, assuming the second-order finite-difference discretization.

\textbf{Memory saving for system matrix.} The discrete curl--curl operator requires $\mathrm{nnz}\approx 13N_{\mathrm{dof}}\approx 39N$ as shown in Figure~\ref{fig:matrix}. In contrast, our matrix-free implementation eliminates the need to store all matrix coefficients and their indices required for compressed sparse matrices.

\textbf{Memory saving in preconditioner.}  In the \Aphi{} preconditioner $\mathbf{M}_{\mathrm{A}\phi}^{-1}=[\mathbf{I},\nabla] \widetilde{\mathbf{Q}}^{-1}\begin{bmatrix}\mathbf{I}\\-\nabla\cdot\end{bmatrix}$  defined in Appendix \ref{app:aphi} (equations \ref{eq:aphi3} and \ref{eq:aphipreco}), the ungauged block operator is
\begin{displaymath}
\mathbf{Q}=\begin{pmatrix}
\mathbf{Q}_{\mathrm{aa}}=\nabla\times\nabla\times - \mathrm{i}\omega\mu\boldsymbol{\sigma} &
 \mathbf{Q}_{\mathrm{a}\phi} = -\mathrm{i}\omega\mu\boldsymbol{\sigma} \nabla \\
\mathbf{Q}_{\phi\mathrm{a}} = \mathrm{i}\omega\mu\nabla\cdot\boldsymbol{\sigma}&
\mathbf{Q}_{\phi\phi} = \mathrm{i}\omega\mu\nabla\cdot\boldsymbol{\sigma}\nabla
\end{pmatrix}.
\end{displaymath}
which involves a number of linear operators besides the curl--curl operator:
\begin{itemize}
\item Gradient ($\nabla$) and divergence ($\nabla\cdot$) operators: $\mathrm{nnz}\approx 6N$ each, as they combine three first derivatives $\partial_x \phi = (\phi_{i+1} - \phi_i) / \Delta x_{i+0.5}$, leading to $2$ non-zero elements per grid.
 \item Laplacian/Poisson operator ($\nabla \cdot \boldsymbol{\sigma} \nabla$): $\mathrm{nnz}\approx 7N$ due to a 7-point stencil.
\end{itemize}
Ignoring boundary corrections, Table~\ref{tab:nnz} gives approximately $58N$ stored entries for $\mathbf{Q}$, because the electric-field block has approximately $3N$ rows. The mappings $[\mathbf{I},\nabla]$ and $[\mathbf{I};-\nabla\cdot]$ each contain approximately $9N$ entries if stored explicitly: $3N$ identity entries and $6N$ derivative entries. These counts describe operator storage, not a separately assembled dense inverse. Working vectors and any preconditioner factors require additional storage. CSC or CSR storage also requires one integer index per nonzero and a column- or row-pointer array; COO storage requires two indices per nonzero. These stencil estimates explain the sources of memory use but do not constitute a byte-for-byte reconstruction of Figure~\ref{fig:memory}.
With memory reduction in both the system matrix and preconditioners, our matrix-free method achieves great memory saving in comparison to EM3DANI. The impact is more pronounced when source-dependent meshing is applied to process real marine CSEM data, involving varying system matrices for each source.

\begin{table}[h]
\centering
\caption{Leading-order nonzero counts for each block of the matrix $\mathbf{Q}$ in the \Aphi{} preconditioner, with $N$ denoting the number of cells and boundary corrections omitted.}\label{tab:nnz}
\begin{tabular}{|l|c|}
  \hline
  Matrix block of $\mathbf{Q}$ & nnz\\
  \hline
 $\mathbf{Q}_{\mathrm{aa}} = \nabla\times\nabla\times - \mathrm{i}\omega\mu\boldsymbol{\sigma}$&  $39N$\\
 $\mathbf{Q}_{\mathrm{a}\phi} = -\mathrm{i}\omega\mu\boldsymbol{\sigma} \nabla$&  $6N$\\
 $\mathbf{Q}_{\phi\mathrm{a}} = \mathrm{i}\omega\mu\nabla\cdot\boldsymbol{\sigma}$&  $6N$\\
  $\mathbf{Q}_{\phi\phi} = \mathrm{i}\omega\mu\nabla\cdot\boldsymbol{\sigma}\nabla$&  $7N$\\
  \hline
\end{tabular}
\end{table}

\section{Numerical Examples}

We now evaluate the accuracy and efficiency of our matrix-free FDFD methods using two 3D models. The first is a layered 1D structure, for which a semi-analytical solution can be computed using the empymod software \citep{werthmuller2017open}. The second is the well-established Marlim R3D marine CSEM benchmark model \citep{carvalho2017marlim}, with reference responses computed using the EMGS proprietary software SBLwiz \citep{correa2019marlim}.
For both models, the region of interest is extended by padding the outer sides with $n_{\mathrm{b}}=10$ exponentially growing cells (the top air padding is omitted in Method 2), moving the outer boundaries away from the region of interest. Model parameters defined on finite-difference nodes are interpolated to staggered grid locations using arithmetic averaging for horizontal conductivity and harmonic averaging for vertical conductivity \citep{Yang_2023_libEMM}. The iterative solvers are terminated when the relative residual falls below $10^{-8}/(f/\mathrm{Hz})$, where $f$ is the frequency and the relative residual is $\|\mathbf{r}_k\|_2/\|\mathbf{r}_0\|_2$. All solves start from zero. A maximum iteration count also terminates a run.
Because our FDFD modelling employs a total-field formulation rather than a primary–secondary field decomposition, the computed fields are less accurate very close to the source. We therefore restrict our analysis to receivers located at offsets greater than 1 km. The simulation runs on Ubuntu 22.04 OS using Intel Core i5-12500H CPU with 15 GiB RAM memory.

\subsection{Layered model with VTI anisotropy}

\begin{figure}[!htb]
\centering
\includegraphics[width=0.7\linewidth]{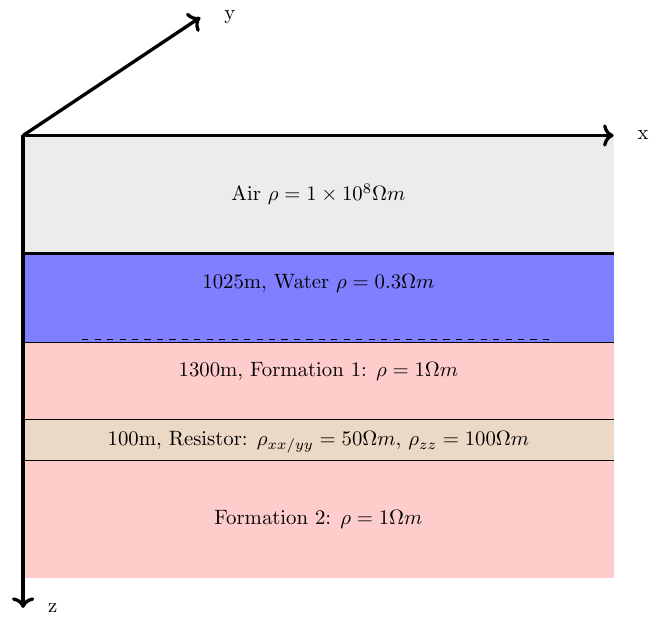}
\caption[Layered 1D model containing a VTI anisotropic resistor.]{Layered 1D model containing a VTI anisotropic resistor (anisotropy ratio $\lambda = \sqrt{\rho_{\mathrm{max}}/\rho_{\mathrm{min}}} = \sqrt{2}$).}\label{fig:model1d}
\end{figure}

The layered 1D model, illustrated in Figure~\ref{fig:model1d}, consists of a 1025 m seawater layer (0.3 $\Omega\,\mathrm{m}$) overlying a background sedimentary sequence of 1 $\Omega\,\mathrm{m}$. A 100 m thick resistive layer with vertical transverse isotropy (VTI) is embedded within the sediments. An $x$-directed electric dipole source is positioned 50 m above the seafloor, and a line of receivers spanning 20 km records the CSEM response at the seafloor.

We model three representative frequencies (0.25 Hz, 0.75 Hz and 1.25 Hz) using an $x$-directed point source located at the horizontal center of the domain, 50 m above the seafloor. The results are compared against the semi-analytical reference solution computed with empymod. Both matrix-free methods are tested on an input grid of dimensions $n_x \times n_y \times n_z = 100 \times 100 \times 100$ ($n_1=n_2=n_3=n_x+2n_{\mathrm{b}}=120$ for Method 1; Method 2 uses $n_3=110$), giving approximately 5.3 million electric-field unknowns for Method 1 and 4.8 million for Method 2.

\begin{figure}[!htb]
  \centering
  \includegraphics[width=\linewidth]{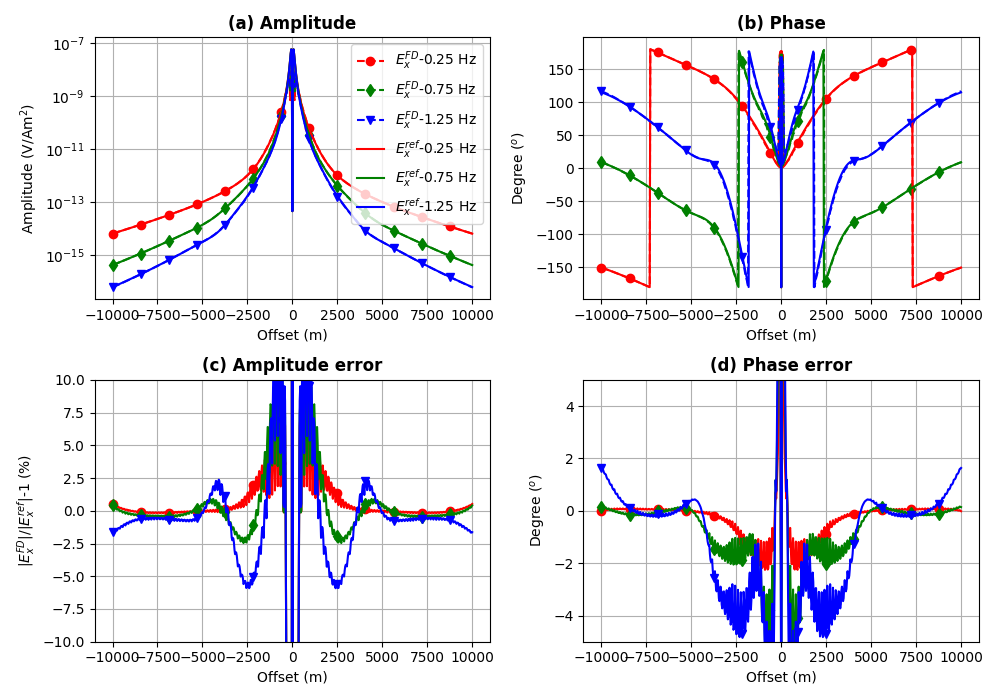}
  \caption{Comparison between FDFD modelling using Method 1 and 1D reference solution (empymod) for $E_x$ component: (a) amplitude; (b) phase; (c) amplitude error; (d) phase error. }\label{fig:exmethod1}
\end{figure}

\begin{figure}[!htb]
  \centering
  \includegraphics[width=\linewidth]{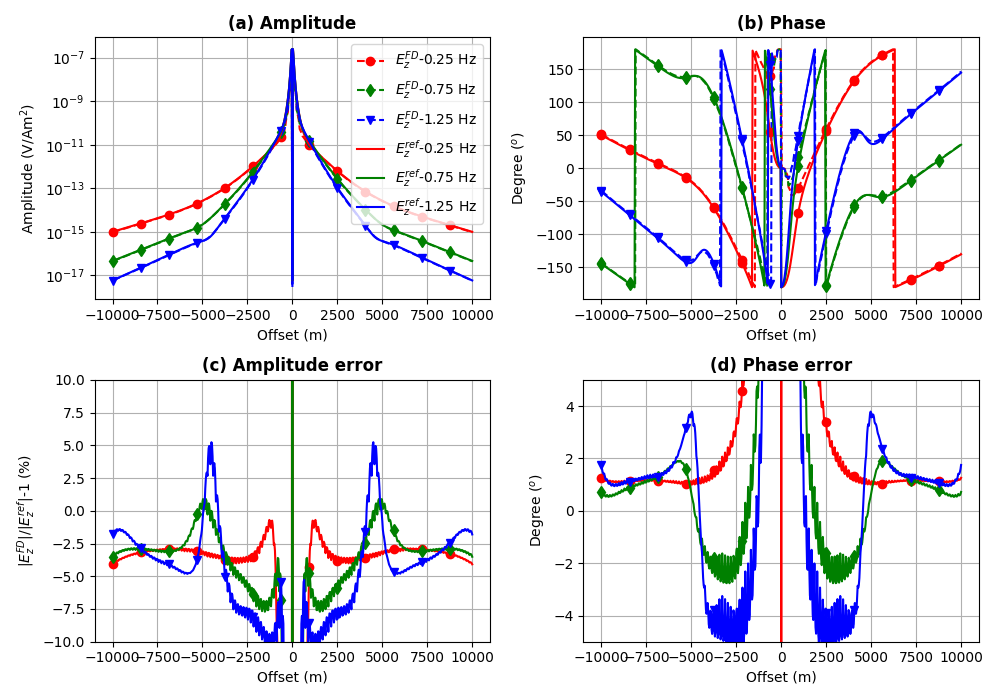}
  \caption{Comparison between FDFD modelling using Method 1 and 1D reference solution (empymod) for $E_z$ component: (a) amplitude; (b) phase; (c) amplitude error; (d) phase error. }\label{fig:ezmethod1}
\end{figure}

Figures \ref{fig:exmethod1} and \ref{fig:ezmethod1} show the inline $E_x$ and $E_z$ components computed with Method 1 at the three frequencies (the inline $E_y$ component is negligible for an $x$-directed source and is omitted). Data are recorded at 641 equally spaced receivers within [-10,10] km. The signed relative amplitude error is defined as $|E^{\mathrm{FD}}/E^{\mathrm{ref}}| - 1$, and the phase difference as $\angle (E^{\mathrm{FD}}/E^{\mathrm{ref}})$. The errors depend on frequency and offset, with larger deviations near the source and at some intermediate offsets; Figure \ref{fig:exmethod1} shows the full comparison. The $E_z$ component (Figure \ref{fig:ezmethod1}) exhibits slightly larger errors, which become more pronounced at higher frequencies; however, this component is seldom used in practical marine CSEM inversion.

\begin{figure}[!htb]
  \centering
  \includegraphics[width=\linewidth]{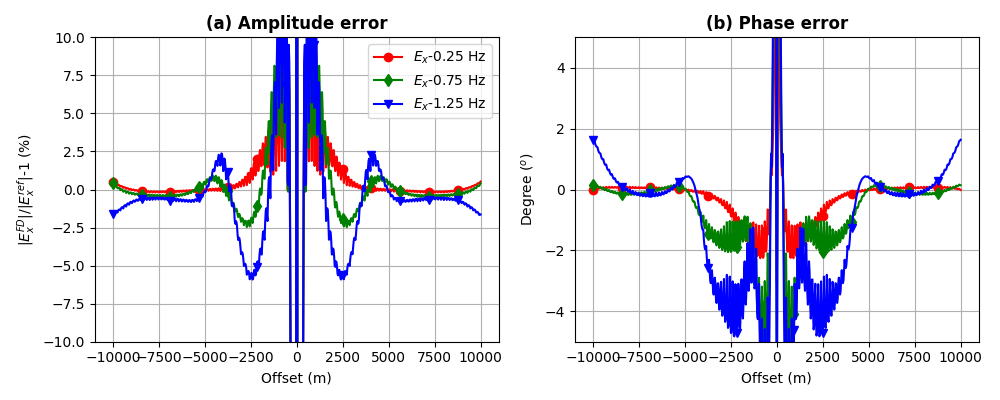}
  \caption{Comparison between FDFD modelling using Method 2 and 1D reference solution (empymod) for $E_x$ component: (a) amplitude error; (b) phase error. }\label{fig:exmethod2}
\end{figure}

\begin{figure}[!htb]
  \centering
  \includegraphics[width=\linewidth]{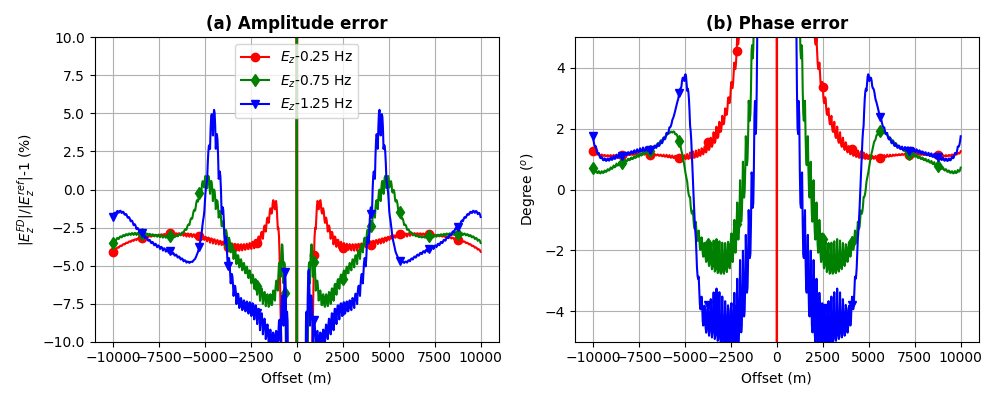}
  \caption{Comparison between FDFD modelling using Method 2 and 1D reference solution (empymod) for $E_z$ component: (a) amplitude error; (b) phase error. }\label{fig:ezmethod2}
\end{figure}

Method 2 also shows comparable accuracy. Because the modelled responses overlay the reference curves almost exactly, we omit the direct comparison plots and instead present only the amplitude and phase errors for $E_x$ and $E_z$ in Figures \ref{fig:exmethod2} and \ref{fig:ezmethod2}. The error levels are similar to those of Method 1. Overall, the results confirm good agreement between our FDFD solutions and the reference data.

\begin{figure}[!htb]
  \centering
  \includegraphics[width=0.7\linewidth]{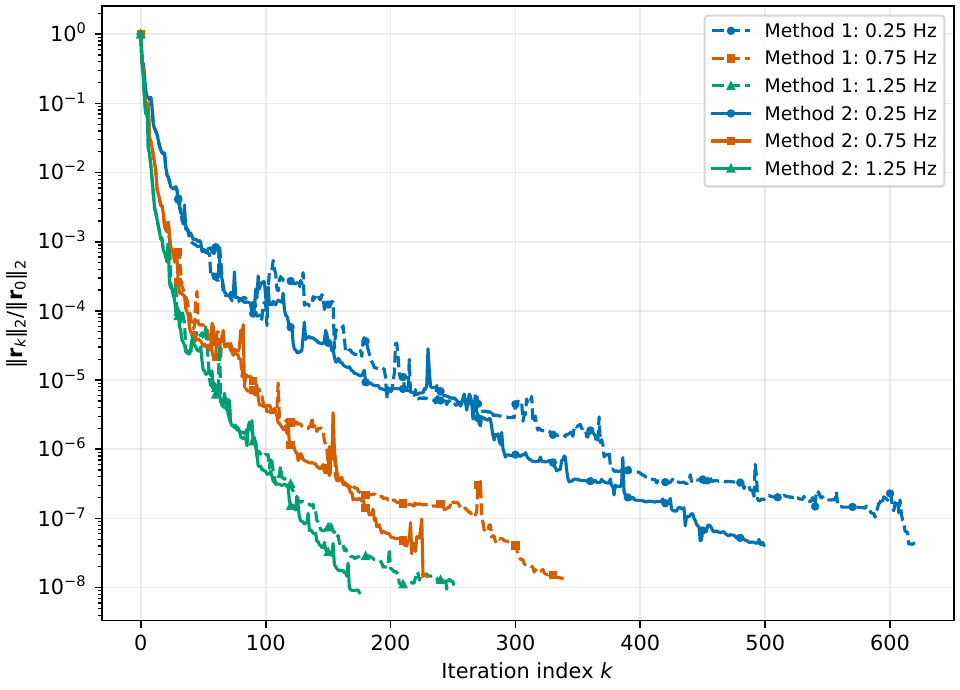}
  \caption{Residual histories of right-preconditioned BiCGSTAB for the two FDFD methods at three frequencies. The archived logs record residuals before each update, so the final successful update is not shown.}\label{fig:convergence}
\end{figure}

Figure~\ref{fig:convergence} shows the convergence history for both methods using a right-preconditioned BiCGSTAB solver at three frequencies. Although the stopping threshold $10^{-8}/(f/\mathrm{Hz})$ is looser at lower frequency, the lower-frequency simulations still require more iterations, indicating a genuine frequency dependence in the linear-system convergence.
The system matrix for Method 2 is expected to have a smaller condition number than that of Method 1, though a direct verification by constructing the full matrix is impractical. The convergence behavior in Figure~\ref{fig:convergence} demonstrates improved performance of the combined operator and preconditioner, without establishing a condition-number bound: Method 2 consistently requires fewer iterations than Method 1 to meet the same convergence criterion at all frequencies.

Table~\ref{table:runtime1d} summarizes the runtime and iteration counts for the different methods applied to the 1D layered model. For comparison, we also run a matrix-free multigrid simulation using the emg3d solver under the same convergence criterion. Method 2 clearly outperforms Method 1 when using a pure iterative solver. While emg3d converges faster than both methods at 0.25 Hz and 0.75 Hz, Method 2 demonstrates an even faster convergence than Method 1 and emg3d at 1.25 Hz. Given this consistent performance advantage, we adopt Method 2 for all subsequent tests.

\begin{table}
  \centering
  \caption{Runtime and completed iterations for the layered model. BiCGSTAB counts include the final successful update; the archived solver uses a zero-based iteration index.}\label{table:runtime1d}
\begin{tabular}{|c|cc|cc|cc|}
\hline
\multirow{2}{*}{Frequency/Hz} & \multicolumn{2}{c|}{emg3d}
  & \multicolumn{2}{c|}{Method 1}
  & \multicolumn{2}{c|}{Method 2} \\
\cline{2-7}
 & Time/s & \# F cycles & Time/s & \# Iterations & Time/s & \# Iterations \\
\hline
0.25 & 299 & 24 & 532.22 & 621 & 501.52 & 500 \\
0.75 & 220 & 18 & 290.08 & 342 & 227.72 & 230 \\
1.25 & 190 & 16 & 219.73 & 252 & 174.84 & 176 \\
\hline
\end{tabular}
\end{table}

\subsection{Marlim R3D model}

The Marlim R3D dataset \citep{carvalho2017marlim} is a widely used benchmark model for marine controlled-source electromagnetic (CSEM) forward modelling. It represents a realistic deep-water petroleum setting, inspired by the Marlim oil field offshore Brazil, where highly resistive hydrocarbon reservoirs are embedded within conductive marine sediments.
\citet{correa2019marlim} provide reference CSEM responses for this model using EMGS's proprietary software SBLwiz, which implements a modified domain finite-difference time-domain (FDTD) algorithm \citep{Maao_2007_FFT}. Several open-source modelling packages have been successfully benchmarked against this reference data, showing excellent agreement \citep{dieter2021torwards, qin2025hp, weiss2025evaluation}.

\begin{figure}[!htb]
  \centering
  \subfloat[]{\includegraphics[width=0.48\linewidth]{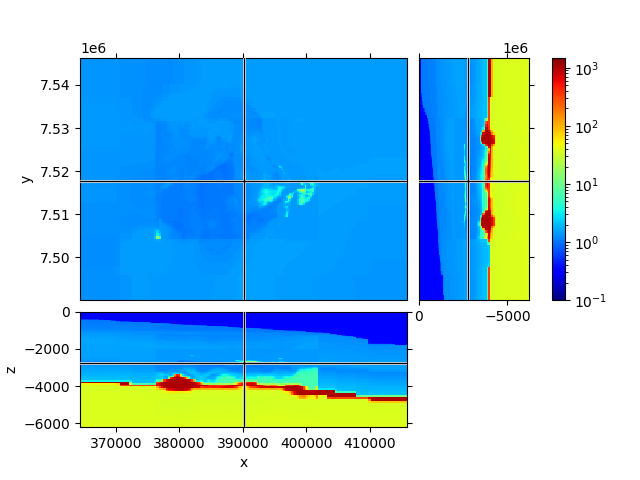}\label{fig:mr3drhoh}}
  \subfloat[]{\includegraphics[width=0.48\linewidth]{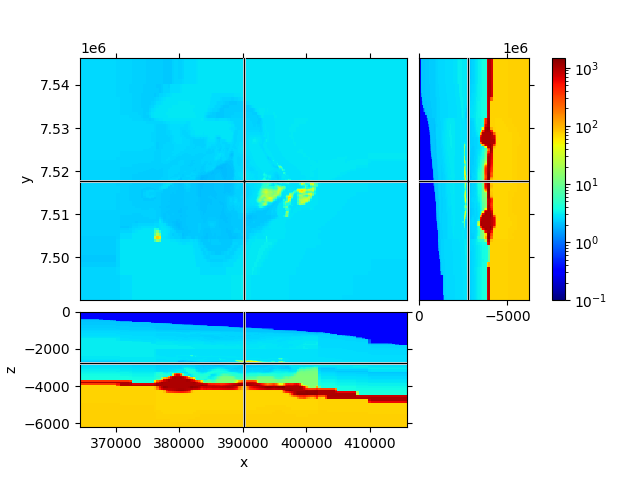}\label{fig:mr3drhov}}\\
  \caption{Marlim R3D resistivity model: (a) horizontal resistivity $\rho_{\mathrm{h}}$ and (b) vertical resistivity $\rho_{\mathrm{v}}$. Coordinates are in metres and resistivity is in $\Omega\,\mathrm{m}$.}\label{fig:mr3dmodel}
\end{figure}

\begin{figure}[!htb]
  \centering
  \includegraphics[width=\linewidth]{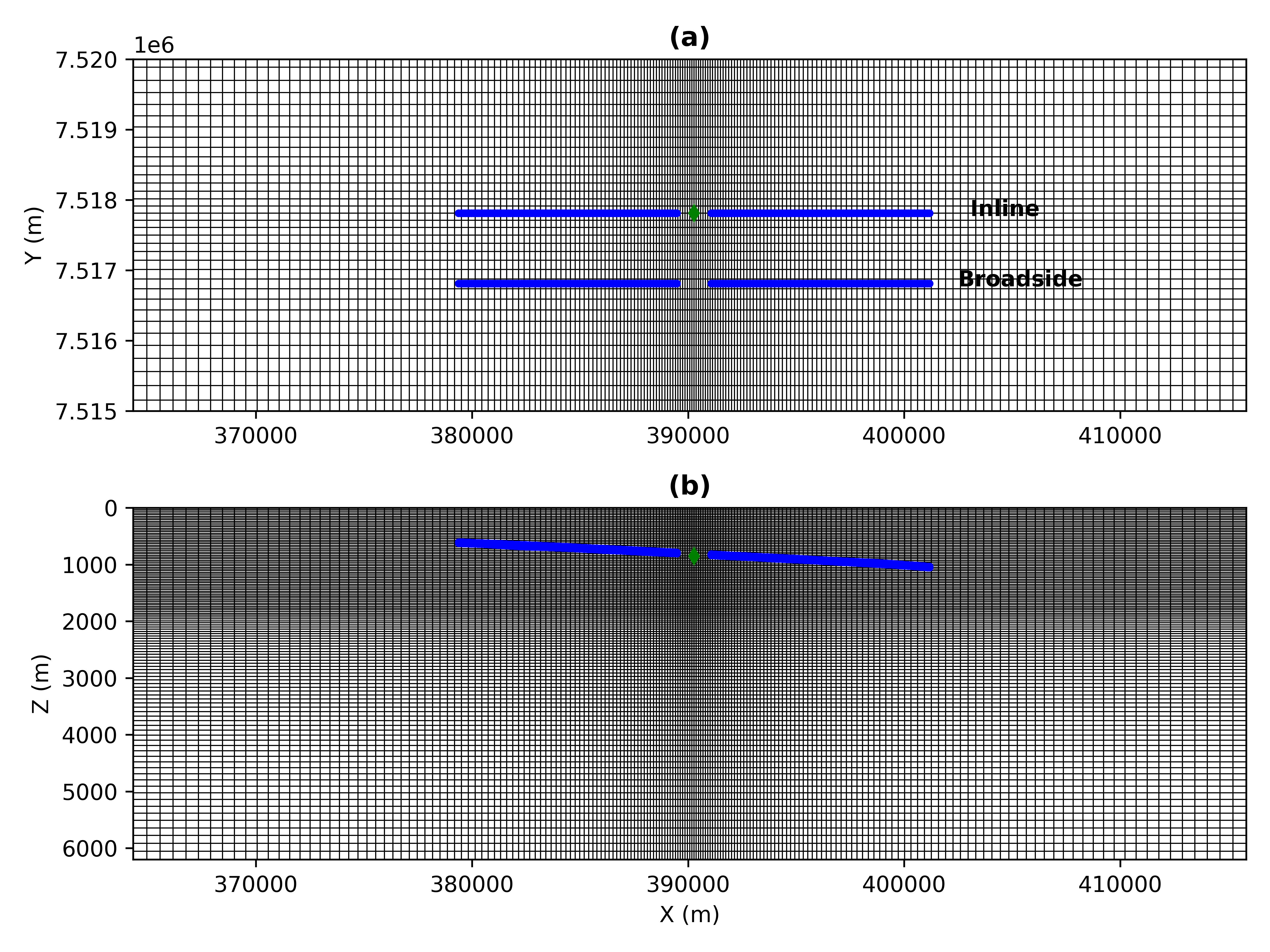}
  \caption{Nonuniform grid for FDFD in Marlim R3D model: (a) X-Y cross section; (b) X-Z cross section. The green diamond and blue dots indicate the source and receivers, respectively, for the inline and broadside geometries.}\label{fig:mr3dmesh}
\end{figure}

\begin{figure}[!htb]
  \centering
  \includegraphics[width=\linewidth]{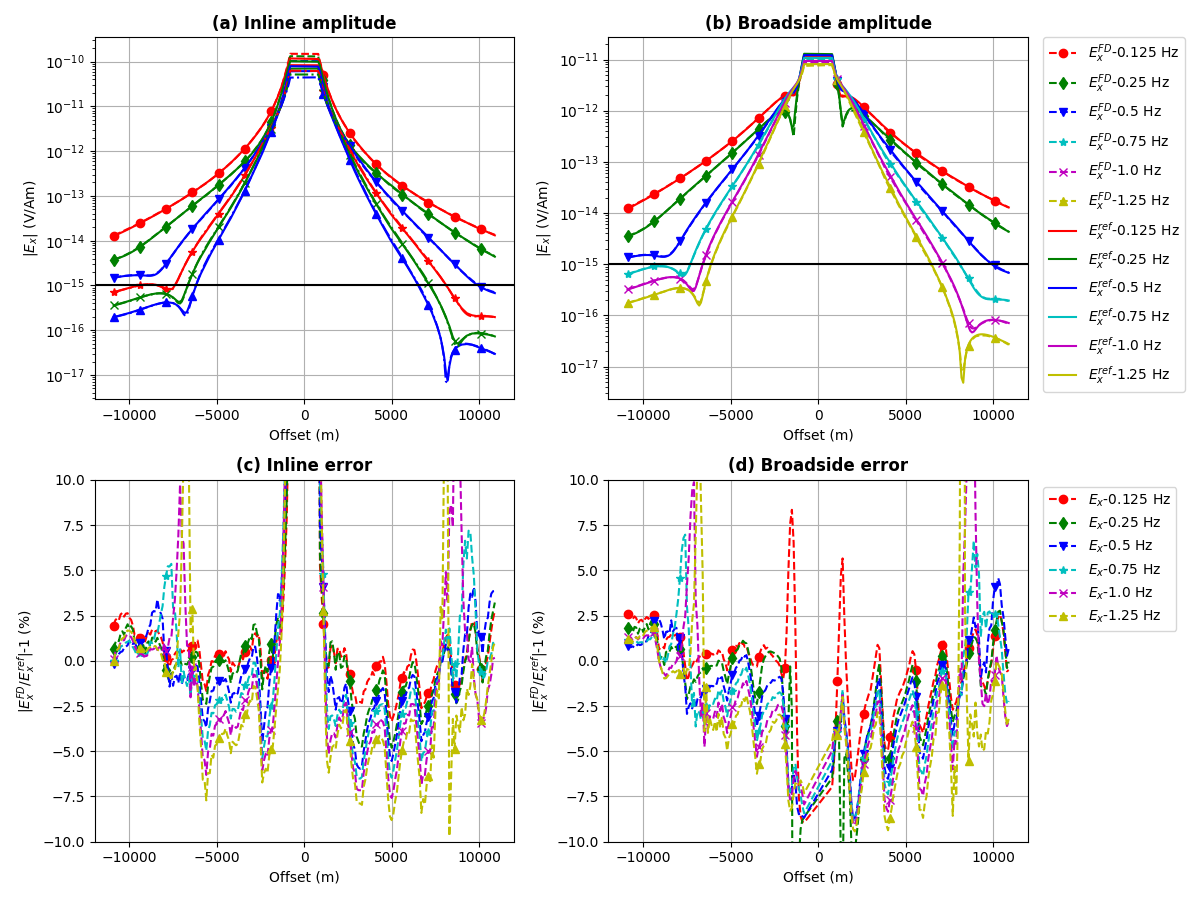}
  \caption{Comparison of the modelling results by our FDFD method with reference solution in published work for Marlim R3D: (a) Inline amplitude; (b) Broadside amplitude; (c) Inline amplitude difference; (d) Broadside amplitude difference. The 0.125- and 0.25-Hz responses are obtained at the iteration limit and do not satisfy the prescribed residual tolerance.}\label{fig:mr3dcomparison}
\end{figure}

\begin{figure}[!htb]
  \centering
  \includegraphics[width=0.7\linewidth]{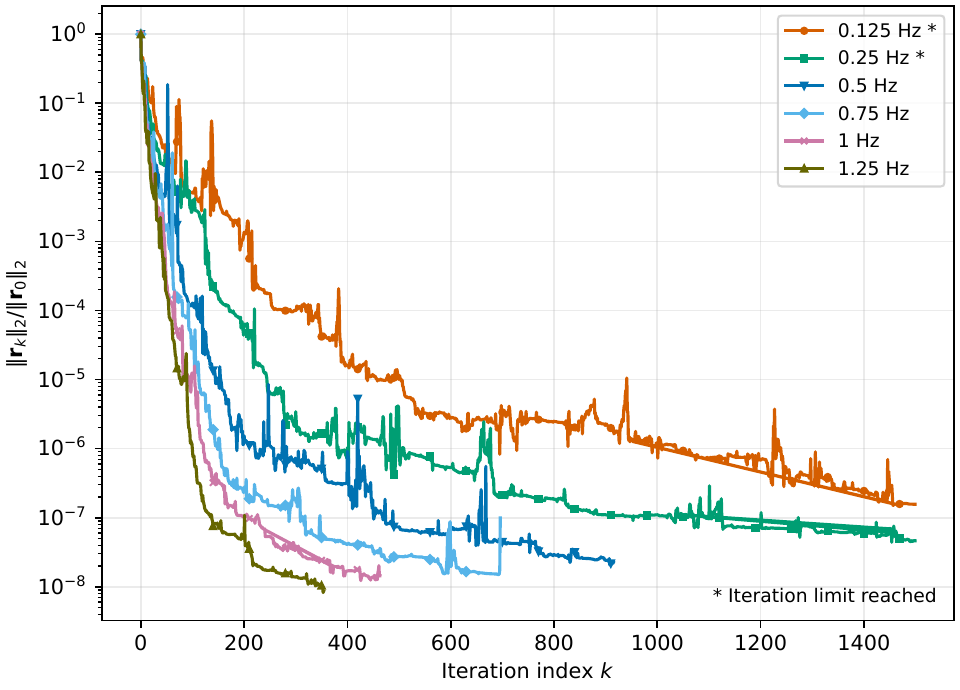}
  \caption{Residual histories for Method 2 at six frequencies in the Marlim R3D model. The 0.125- and 0.25-Hz runs terminate at the iteration limit without meeting the residual tolerance. The logs record residuals before each update; final successful updates for the converged runs are not included.}\label{fig:mr3dconvergence}
\end{figure}

The model's horizontal and vertical resistivity distributions are shown in Figure~\ref{fig:mr3dmodel}. For our study, we resample the original model onto a nonuniform rectilinear mesh with dimensions $n_x \times n_y \times n_z = 180 \times 120 \times 120$ (resulting in a problem of degree of freedom $N_{\mathrm{dof}}=11064870$), as illustrated in Figure~\ref{fig:mr3dmesh}. To validate our matrix-free algorithm, we use the same source and receiver configurations—both inline and broadside geometries—as described in \citet{dieter2021torwards}, simulating six frequencies: 0.125, 0.25, 0.5, 0.75, 1.0, and 1.25 Hz.
Figure~\ref{fig:mr3dcomparison} demonstrates a high degree of consistency between our modelling results and the reference solutions from \citet{correa2019marlim}. For these simulations, we set a maximum iteration limit of 1500 and use a convergence tolerance of $10^{-8}/f$. The runtime and iteration counts are summarized in Table~\ref{fig:mr3druntime}. The total memory footprint is approximately 2.2 GB, with each iteration of the preconditioned BiCGSTAB solver requiring an average of 2.77 seconds.
The convergence history for Method 2, shown in Figure~\ref{fig:mr3dconvergence},
  reveals that lower frequencies require more iterations because the
  conductivity term provides weaker regularization relative to the curl--curl
  term. The two lowest-frequency Marlim runs reach the maximum iteration
  limit before attaining the prescribed residual thresholds; they should
  therefore not be interpreted as fully converged linear solves.

\begin{table}
  \centering
  \caption{Runtime and iteration counts for Method 2 in the Marlim R3D model. Asterisks mark runs that stop at 1500 iterations without reaching the prescribed residual tolerance; their times are elapsed times to the iteration limit, not times to convergence. Counts for converged runs include the final successful update, converting the zero-based solver index to completed iterations.}\label{fig:mr3druntime}
\begin{tabular}{|c|cccccc|}
\hline
Frequency/Hz & 0.125 & 0.25 & 0.5 & 0.75 & 1.0 & 1.25\\
\hline
Time/s & $4165.05^{*}$ & $4156.60^{*}$ & 2540.89 & 1934.44 & 1290.76 & 991.92\\
\# Iterations & $1500^{*}$ & $1500^{*}$ & 916 & 697 & 464 & 355\\
\hline
\end{tabular}
\end{table}

\section{Discussion}

We highlight the critical role of a matrix-free preconditioner combined with a fast, memory-efficient linear solver. In practice, the pure BiCGSTAB method without preconditioning diverges rapidly. While the Schur complement $\mathbf{S}$ in equation~\ref{eq:eearth} formally guides the construction of an approximate inverse preconditioner, this approach fundamentally differs from the wavenumber-domain manipulations used to impose the air-earth boundary condition.

The iteration counts also show a clear frequency dependence. For the layered
model, the stopping thresholds are $4.0\times10^{-8}$, $1.333\times10^{-8}$,
and $8.0\times10^{-9}$ at 0.25, 0.75, and 1.25~Hz, respectively, while the
iteration counts decrease from 621 to 252 for Method~1 and from 500 to 176
for Method~2 as frequency increases. Thus, the slower convergence at low
frequency cannot be attributed to a stricter stopping criterion. It is
consistent with the frequency-dependent conditioning of the diffusive Maxwell
operator: as frequency decreases, the conductivity term provides weaker
regularization relative to the curl--curl term, so gradient-like components
become less strongly controlled and form a near-nullspace. The finite domain,
conductivity, and boundary conditions remove the exact non-uniqueness, but
these weakly controlled modes can still degrade Krylov convergence. The
LU-SGS and Schur-complement preconditioners improve convergence, but do not
provide frequency-independent treatment of these low-frequency modes.

The Marlim results are consistent with this interpretation. The runs at 0.125
and 0.25~Hz reach the maximum of 1500 iterations without attaining their
prescribed thresholds, whereas the higher-frequency runs converge in fewer
iterations. The response comparison remains useful, but agreement at selected receivers does not establish convergence of the full linear system. The runtimes for these two runs are elapsed times to the iteration limit, not times to convergence.

In pursuit of a fully matrix-free algorithm—both for matrix-vector multiplication and preconditioning—we find that flexible GMRES (FGMRES), preconditioned by an inner GMRES iteration \citep{saad1993flexible}, also performs well for our second approach employing the air-earth boundary condition. However, the growth of Arnoldi vectors within the Krylov subspace makes this solver memory intensive. It is therefore not advisable when the algorithm is subject to strict memory constraints.

Higher-order extensions of the matrix-free framework require wider staggered stencils, consistent boundary treatment, and corresponding changes to the preconditioner \citep{Yang_2023_HFDNU}. Wider stencils increase the number of stored coefficients in an assembled implementation; the increase is not generally exponential in the order. Matrix-free evaluation avoids storing those coefficients, although arithmetic and temporary-storage costs can still increase. Such extensions require separate validation. Parallelization on CUDA-based GPU architectures is another potential direction \citep{Yang_2021_GPU_CSEM,Yang_2023_libEMM}.

For large-scale 3D problems, matrix-storage methods are often limited by memory-bandwidth constraints, as loading data into the processor becomes a bottleneck in modern architectures where memory access is significantly slower than CPU processing speeds. By drastically reducing memory traffic, matrix-free algorithms therefore have the potential to outperform matrix-storage implementations. A direct comparison will become possible once a storage-based version of the same algorithm is developed in the future.

\section{Conclusion}

We develop two matrix-free iterative methods for solving the linear systems arising from FDFD discretization in CSEM modelling.
The first method imposes a Dirichlet boundary condition by extending the computational domain with progressively larger finite-difference cells. The second method excludes air resistivity from the input and instead enforces an air-earth boundary condition at the top of the domain, effectively simulating airwave propagation. For both approaches, we design effective preconditioners based on a direct LU-SGS approximation of the curl--curl operator and by relating a Schur complement to the full system matrix prior to domain decomposition. By avoiding explicit matrix storage, our scheme achieves a substantial reduction in memory usage, which is especially advantageous for large-scale CSEM simulations.
Numerical tests confirm that both methods deliver good accuracy and convergence. Although restricted to flat-earth or marine environments, the second method outperforms the first, reaching the same convergence tolerance in fewer iterations.

\section*{Acknowledgments}

Pengliang Yang was supported by National Natural Science Foundation of China (Grant No. 42274156). Pengliang Yang appreciates the inspiring discussions with Ce Qin (Henan Polytechnic University) and Ronghua Peng (China University of Geosciences). 

\section*{Data Availability}

The Marlim R3D data used in this article are publicly available on the web: \url{https://zenodo.org/records/1256787}.
The code of the proposed algorithm is shared via github repository: \url{https://github.com/yangpl/demo_matrixfree_csem}.

\bibliographystyle{apalike}
\bibliography{ref}

\appendix

\section{Potential Field Preconditioning}\label{app:aphi}

The \Aphi{} preconditioner is derived from a potential decomposition, which expresses the electric field as
\begin{equation}\label{eq:helmholtz}
\mathbf{e} = \mathbf{a} + \nabla \phi,
\end{equation}
where $\mathbf{a}$ is a vector potential and $\phi$ is a scalar potential. This representation is not unique: $\mathbf{a}\mapsto\mathbf{a}+\nabla\psi$ and $\phi\mapsto\phi-\psi$ leave $\mathbf{e}$ unchanged. A gauge condition, such as $\nabla\cdot\mathbf{a}=0$, and compatible boundary conditions are required for a unique potential solution. Substituting this into the governing Maxwell's equation yields:
\begin{equation}\label{eq:aphi1}
(\nabla \times \nabla \times - \mathrm{i} \omega \mu \boldsymbol{\sigma}) \mathbf{a} - \mathrm{i} \omega \mu \boldsymbol{\sigma} \nabla \phi = \mathrm{i} \omega \mu \mathbf{j}_s.
\end{equation}
Taking the divergence of this equation gives:
\begin{equation}\label{eq:aphi2}
-\mathrm{i} \omega \mu [\nabla \cdot (\boldsymbol{\sigma} \mathbf{a}) + \nabla \cdot (\boldsymbol{\sigma} \nabla \phi)] = \mathrm{i} \omega \mu \nabla \cdot \mathbf{j}_s.
\end{equation}
The equations \ref{eq:aphi1} and \ref{eq:aphi2} form the coupled linear system:
\begin{equation}\label{eq:aphi3}
\underbrace{\begin{bmatrix}
    \nabla \times \nabla \times - \mathrm{i} \omega \mu \boldsymbol{\sigma} & -\mathrm{i} \omega \mu \boldsymbol{\sigma} \nabla \\
    \mathrm{i} \omega \mu \nabla \cdot \boldsymbol{\sigma} & \mathrm{i} \omega \mu \nabla \cdot \boldsymbol{\sigma} \nabla
\end{bmatrix}}_{\mathbf{Q}}
\begin{bmatrix}
    \mathbf{a} \\
    \phi
\end{bmatrix} =
\begin{bmatrix}
    \mathbf{I} \\
    -\nabla \cdot
\end{bmatrix}
\mathrm{i} \omega \mu \mathbf{j}_s.
\end{equation}

The second block row of equation \ref{eq:aphi3} is the negative divergence of the first. Thus, the displayed ungauged matrix $\mathbf{Q}$ is singular and its ordinary inverse is not defined. In a preconditioner, a specified approximate block solve or a gauge-fixed system is used instead. Writing its action as $\widetilde{\mathbf{Q}}^{-1}$ gives
\begin{equation}\label{eq:aphipreco}
\mathbf{M}^{-1}_{\mathrm{A}\phi}=
\begin{bmatrix}\mathbf{I}&\nabla\end{bmatrix}
\widetilde{\mathbf{Q}}^{-1}
\begin{bmatrix}\mathbf{I}\\-\nabla\cdot\end{bmatrix}
\approx \mathbf{A}_{\mathrm{E}}^{-1}.
\end{equation}
Here, $\widetilde{\mathbf{Q}}^{-1}$ denotes the approximate solve, not the exact inverse of the ungauged matrix. The LU-SGS application used for potential-based preconditioning is described by \citet{peng2021em3dani}; related potential and auxiliary-space approaches are discussed by \citet{weiss2013AphiD,Haber2015book,Zhu_2006_multigrid_FE_ch6,han20183d}.

\end{document}